# Leveraging kinetic limitations to enhance the thermal and mechanical stability of metastable $V_{0.25}Al_{0.25}N_{0.50}$ via oxygen addition

Matej Fekete[1,2*], Deborah Neuß[1], Marcus Hans[1], Ganesh Kumar Nayak[1], Zsolt Czigány[3], Fedor F. Klimashin[4], Soheil Karimi Aghda[1], Daniel Primetzhofer[5], Jochen M. Schneider[1]

[1]Materials Chemistry, RWTH Aachen University, Kopernikusstr. 10, D-52074 Aachen, Germany

[2]Department of Plasma Physics and Technology, Masaryk University, Kotlářská 267/2, CZ-61137 Brno, Czech Republic

[3]Institute for Technical Physics and Materials Science, HUN-REN Centre for Energy Research, Konkoly-Thege Miklós út 29-33, H-1121 Budapest, Hungary

[4]Empa – Swiss Federal Laboratories for Materials Science and Technology, Laboratory for Mechanics of Materials and Nanostructures, Feuerwerkerstr. 39, Thun 3602, Switzerland

[5]Department of Physics and Astronomy, Uppsala University, Regementsvägen 10, S-75120 Uppsala, Sweden

[*]Corresponding author’s e-mail address: fekete@physics.muni.cz

**Keywords:** VAlN, VAlON, thermal stability, magnetron sputtering, HPPMS

## Abstract (246/ 250 words)

To investigate the effect of oxygen incorporation, the thermal and mechanical stability of high power pulsed magnetron sputtered $V_{0.25}Al_{0.25}N_{0.50}$ was compared with that of $V_{0.24}Al_{0.25}O_{0.11}N_{0.40}$. The thermal stability limit after vacuum annealing between 600 and 1300 °C for 30 minutes was defined by the hexagonal B4 phase formation, as detected by selected area electron diffraction. While hexagonal B4 phase formation occurred in $V_{0.25}Al_{0.25}N_{0.50}$ after annealing at 900 °C, no evidence of hexagonal B4 phase formation was detected in $V_{0.24}Al_{0.25}O_{0.11}N_{0.40}$, even after annealing up to 1300 °C, indicating an enhancement in thermal stability exceeding 400 °C due to oxygen incorporation. This tremendous stability enhancement is rationalized by predicted chemical-environment-dependent vacancy formation and diffusion migration energies. Correlating these predictions with spatially resolved compositional and structural analyses reveals that the markedly enhanced thermal stability of $V_{0.24}Al_{0.25}O_{0.11}N_{0.40}$, compared to $V_{0.25}Al_{0.25}N_{0.50}$, originates from kinetically constrained decomposition, ultimately caused by the exceptionally large oxygen vacancy formation energy and the requirement for oxygen mobility to enable hexagonal B4 phase formation. While the hardness of $V_{0.25}Al_{0.25}N_{0.50}$ decreases substantially after annealing at 900 °C due to hexagonal B4 phase formation, the elastic modulus and hardness of $V_{0.24}Al_{0.25}O_{0.11}N_{0.40}$ remain, within experimental uncertainty, unaffected by annealing up to 1300 °C, indicating retained mechanical stability. These findings establish the role of chemical-environment-dependent kinetic limitations in governing the thermal and mechanical stability of metastable $V_{0.25}Al_{0.25}N_{0.50}$ and $V_{0.24}Al_{0.25}O_{0.11}N_{0.40}$ and demonstrate how the incorporation of elements drastically limiting mobility can be leveraged in design strategies to enhance the thermal stability of metastable coating systems.

## Graphical Abstract

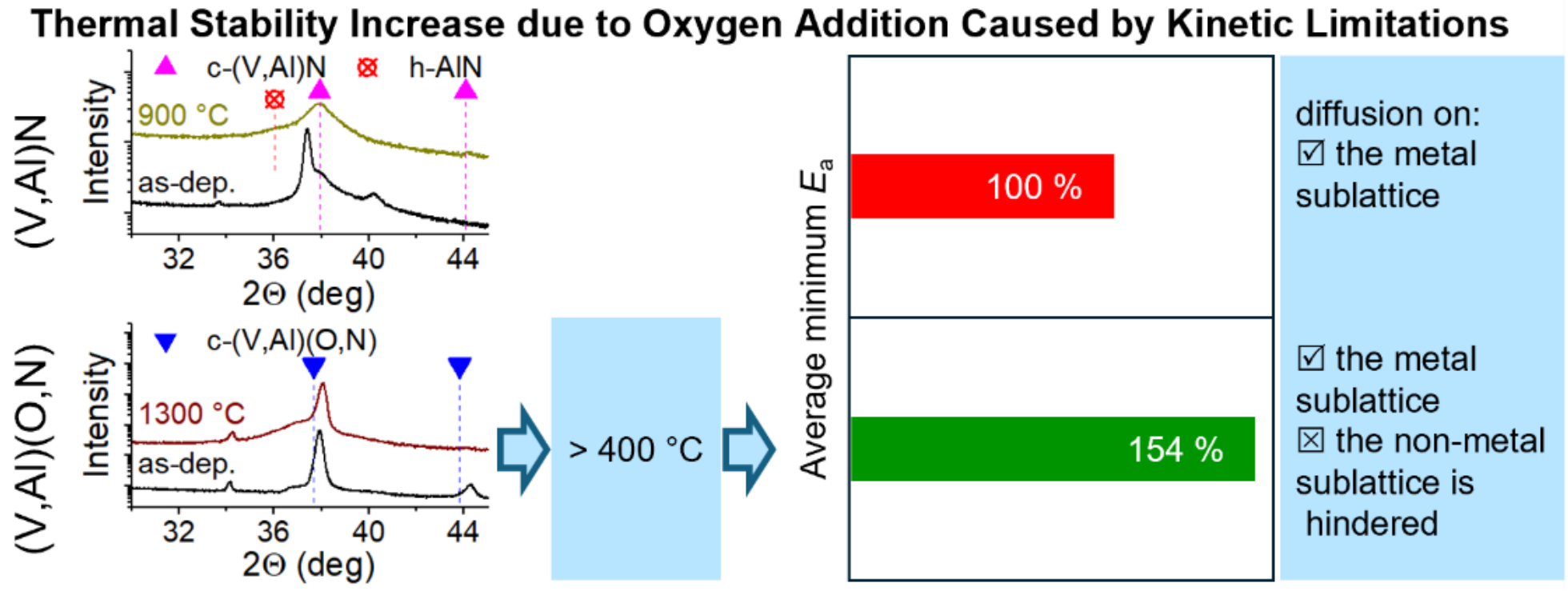

## Introduction

Thermal stability and mechanical integrity are essential for designing protective thin film materials that can withstand harsh environments encountered in cutting [1–3], forming [4,5] and energy conversion applications [6–8]. Today, (Ti,Al)N and (Ti,Al)N-based coating systems are widely used to protect tools and components due to their exceptional thermal, chemical, and mechanical stability [9–13].

The attractive mechanical properties of metastable cubic B1 transition metal aluminum nitrides arise from a complex interplay of metallic, covalent, and ionic bonding [14–16]. Rotert *et al.* [17] using *ab initio* calculations, predicted bulk moduli of approximately 222, 234, 261, and 280 GPa for $TM_{0.5}Al_{0.5}N$ (*TM* = Sc, Cr, Ti, and V, respectively), attributing the variations to differences in electronic structure and transition metal–nitrogen bond lengths. Gibson *et al.* [18] studied the fracture toughness of $TM_{0.5}Al_{0.5}N$ (*TM* = Ti and V) and reported the superior resistance to crack propagation of 4.5 $MPa \cdot m^{1/2}$ in (V,Al)N compared to 1.9 $MPa \cdot m^{1/2}$ in (Ti,Al)N. This observation was rationalized based on measured and predicted larger elastic modulus of the (V,Al)N compared to the (Ti,Al)N, consistent with Griffith's criterion. These exceptional properties position (V,Al)N as a promising candidate for further investigation towards industrial application.

Zhu *et al.* [19] investigated the mechanical properties of cubic B1 $V_{1-x}Al_xN$ solid solution within the compositional range of $x = 0$ to 0.62. The hardness of $V_{1-x}Al_xN$ thin films deposited by direct current (DC) and pulsed-DC magnetron co-sputtering increased to over 30 GPa for $0.48 \leq x \leq 0.57$, reaching more than 40 GPa for $V_{0.48}Al_{0.52}N$. Greczynski et al. [20] reported an increase in the metastable solubility limit for Al in $V_{1-x}Al_xN$ from $x = 0.52$ to 0.75 by utilizing hybrid DC/high power pulsed magnetron sputtering (HPPMS), with the substrate bias synchronized to the metal-ion-rich portion of the HPPMS pulse. The increased solubility of Al is driven by Al ion subplantation; however, it is also accompanied by changes in the film’s stress state [21]. The influence of chemical composition and stress state on the elastic properties of $(V_{1-x}Al_x)_{1-y}N_y$ was systematically studied using density functional theory (DFT) [22]. The authors concluded that the increase in Al content from $x = 0$ to $x = 0.75$ causes a 26 % increase in elastic modulus due to the strong Al-N $sp^3d^2$ hybridization. Additionally, a shift in the stress state from +2 to -6 GPa results in further enhancement of the elastic modulus by up to 16 %, depending on the chemical composition, which was attributed to bond strengthening, as evidenced by a shift in the density of states toward lower energies [22]. Rueß *et al.* [22] also compiled a comprehensive record of published elastic modulus data as a function of Al content in (V,Al)N thin films obtained by experiments and calculations. The reported elastic modulus values span a wide range, from approximately 282 GPa as reported by Ju *et al.* [23] for $V_{0.32}Al_{0.20}N_{0.48}$ (normalized excluding O contamination of 1.6 at. %) to approximately 600 GPa (recalculated from an effective modulus of 401 GPa reported in [19] using the Poisson’s ratio adopted from [22]) for $V_{0.26}Al_{0.28}N_{0.46}$. Within this range, Hans *et al.* [24] reported 491 ± 18 GPa for $V_{0.31}Al_{0.18}N_{0.51}$, while Schoof *et al.* [25] obtained values of 380 ± 20 and 426 ± 13 GPa for dcMS-deposited $V_{0.24}Al_{0.26}N_{0.50}$ and HPPMS-deposited $V_{0.23}Al_{0.27}N_{0.50}$, respectively.

Recently, Karimi Aghda *et al.* [26] examined the effect of ion energy on the elastic properties of (V,Al)N thin films. Their results showed no significant dependence of the elastic modulus on ion kinetic energy. The mechanical behavior was attributed to the formation of Frenkel pairs and the development of compressive intrinsic stress, governed by the balance between ion irradiation-induced defect generation and annihilation [26].

Concerning thermal stability, Hans *et al.* [27] examined annealing-induced changes in $V_{0.31}Al_{0.18}N_{0.51}$ thin films using both integral and locally resolved structure and composition probes. While neither laboratory-based nor synchrotron diffraction data indicated spinodal decomposition after annealing in Ar between 900 and 1300 °C, spatially resolved chemical analysis at the nm scale revealed clear evidence for spinodal decomposition prior to hexagonal B4 phase formation after annealing at 900 °C [27]. In a subsequent study, Hans *et al.* [24] investigated the onset of spinodal decomposition and hexagonal B4 phase formation in $V_{0.31}Al_{0.18}N_{0.51}$ thin films using cyclic vacuum annealing. While spinodal decomposition was initiated between 600 and 700 °C, hexagonal B4 phase formation was detected - via transmission electron microscopy (TEM) and atom probe tomography (APT) - after annealing at 800 °C [24].

Holzapfel *et al.* [28] investigated the thermal stability of cathodic arc deposited (Ti,Al)N and (Ti,Al)(O,N) -containing approximately 14 at. % of oxygen. Based on selected area electron diffraction (SAED) data, the formation of the hexagonal B4 phase was observed in (Ti,Al)N after annealing at 1000 °C and in (Ti,Al)(O,N) at 1300°C. The enhanced thermal stability was explained based on calculated, chemical environment-dependent vacancy formation energies, spatially resolved compositional analysis, and calorimetric data. Energy-dispersive X-ray spectroscopy (EDX) and APT indicated a significantly lower oxygen solubility in the hexagonal B4 solid solution compared to the cubic B1 (Ti,Al)(O,N) phase. Consequently, while the formation of the hexagonal B4 AlN-rich phase in (Ti,Al)N requires mobility only on the metal sublattice (Ti and Al), hexagonal B4 phase formation in (Ti,Al)(O,N) additionally necessitates mobility on the non-metal sublattice. This, in turn, depends on the formation of non-metal vacancies, which require significantly higher temperatures due to their much larger formation energies compared to metal vacancies. This interpretation aligns with calorimetric data, which showed that the energy required to form and grow the hexagonal B4 phase in (Ti,Al)(O,N) is approximately twice that in (Ti,Al)N, thereby accounting for the observed improvement in thermal stability [28].

Zhang *et al.* [29] studied the impact of O-addition on the properties of (Ti,Al)N by experimental and theoretical methods. The ad hoc diffusion barrier energies of Ti and Al were calculated for $Ti_{0.25}Al_{0.25}N_{0.50}$ and $Ti_{0.25}Al_{0.25}O_{0.01}N_{0.484}$. The about 200 °C higher thermal stability of the $Ti_{0.19}Al_{0.28}O_{0.10}N_{0.43}$ system compared to $Ti_{0.22}Al_{0.30}N_{0.48}$ was correlated with up to 10 % increase in the diffusion barrier energy of Al in the presence of oxygen. Diffusion on the non-metal sublattice was not considered. Furthermore, the formation of nano-sized crystalline $Al_2O_3$ was observed for $Ti_{0.19}Al_{0.28}O_{0.10}N_{0.43}$ annealed at 1450 °C and suggested to overcompensate for the hardness loss associated with the formation of the hexagonal B4 phase.

Kümmerl *et al.* [30] investigated the thermal stability of (Cr,Al)N and (Cr,Al)(O,N) – with up to 21 at. % of oxygen – deposited by HPPMS. Independent of the O content, the thermal stability limit was within 1100 and 1150 °C. Based on the calculated local chemical environment, the thermal stability limit was attributed to the breaking of N-metal bonds. The subsequent $N_2$ evaporation generates a significant amount of non-metal vacancies, thereby eliminating the requirement to form O vacancies in (Cr,Al)(O,N) to enable diffusion.

The above review highlights that the effects of oxygen incorporation on the thermal stability of (Ti,Al)N and (Cr,Al)N have been studied. In contrast, the impact of oxygen addition on the thermal stability of (V,Al)N remains unexplored. This is despite the fact that (V,Al)N was reported to exhibit a higher fracture toughness than (Ti,Al)N, which was rationalized by the experimentally determined and theoretically predicted larger elastic modulus of the (V,Al)N compared to the (Ti,Al)N, in accordance with Griffith's criterion [18].

Thus, the thermal stability of $V_{0.25}Al_{0.25}N_{0.50}$ and $V_{0.24}Al_{0.25}O_{0.11}N_{0.40}$ thin films deposited by HPPMS is compared. The films are characterized in terms of chemical composition, crystal structure, morphology, and mechanical properties as a function of annealing temperature. The enhanced thermal stability of oxynitrides compared to the nitride is interpreted based on chemical environment-dependent *ab initio* calculations as well as integral and spatially resolved data from structure and composition analyses.

# Experimental Details

$V_{0.25}Al_{0.25}N_{0.50}$ and $V_{0.24}Al_{0.25}O_{0.11}N_{0.40}$ thin films were synthesized using the High Power Pulsed Magnetron Sputtering (HPPMS) technique in an industrial CemeCon CC 800/9 deposition system. A rectangular (8.8 × 50 cm) composite $V_{0.5}Al_{0.5}$ target (purity > 99.7%) supplied by Plansee Composite Materials GmbH was sputtered utilizing a Melec SIPP200USB-10-500-S pulser in combination with a 10 kW ADL GX 100/1000 DC power supply. The HPPMS power supply was operated with a pulse duration of 50 µs and a duty cycle of 2.5%, delivering time-average power of 3 kW and 2.5 kW for the deposition of the nitride and the oxynitride, respectively.

Depositions were carried out on 10 × 10 mm $\alpha$-$Al_2O_3$ (0001) substrates positioned 10 cm from the target, with the substrate surface oriented parallel to the target surface. The substrates were maintained at a floating potential and held at ~450 °C during deposition. The base pressure at deposition temperature was below $3 \times 10^{-4}$ Pa.

For the nitride film, a total pressure of 0.44 Pa was achieved using an Ar flow of 160 sccm and an $N_2$ flow of 80 sccm introduced 30 seconds after the start of the deposition. The mass flows utilized for depositing $V_{0.24}Al_{0.25}O_{0.11}N_{0.40}$ were 200, 30, and 7.7 sccm for Ar, $N_2$, and $O_2$, respectively. The venting temperature following deposition was kept below 90 °C for the nitride and oxynitride thin films.

Isothermal annealing was performed in a vacuum furnace with a base pressure $< 2 \times 10^{-4}$ Pa. The $V_{0.25}Al_{0.25}N_{0.50}$ samples were annealed at 600, 700, 800, 900, and 950 °C, while the $V_{0.24}Al_{0.25}O_{0.11}N_{0.40}$ samples were annealed at 800, 900, 1000, 1100, 1200, and 1300 °C. Samples were held for 30 minutes at the targeted annealing temperature. Heating and cooling rates were set to 10 °C/min for temperatures up to 1000 °C and 5 °C/min for temperatures above 1000 °C.

Depth profiles of the chemical composition were obtained by time-of-flight elastic recoil detection analysis (ToF-ERDA) at the Tandem Laboratory of Uppsala University [31]. The $^{127}I^{8+}$ primary ions had an energy of 36 MeV, and the detector telescope was located at 45° with respect to the primary ion beam, while the incidence and exit angles were 22.5° with respect to the thin film surfaces. ToF measurements were conducted employing thin carbon foils [32], and recoils were detected with a segmented anode gas ionization chamber [33]. Time-energy coincidence spectra were analyzed using the CONTES software package [34]. Since systematic uncertainties originate from detection efficiencies < 1 for light elements, the nitrogen and oxygen concentrations and uncertainties in the stopping power of recoils [35] were corrected by reference measurements on stoichiometric TiN [36] and a sapphire single crystal, respectively. The total statistical uncertainties were < 4 % relative to the deduced values.

Structural analyses were carried out with a Rigaku SmartLab Type F diffraction system utilizing a Cu Kα radiation source operated at 40 kV and 30 mA in Bragg-Brentano configuration with a fixed - 3° ω offset.

Microstructural characterization of the samples was performed in an FEI Helios Nanolab 660™ dual-beam scanning electron and focused ion beam microscope with Ga ions. Lamellae were extracted along the growth direction of the films. High-angle annular dark field images were acquired using a STEM III detector at an acceleration voltage of 30 kV and a beam current of 50 pA.

Atom probe specimens were extracted from the mid-thickness region of the thin films, oriented perpendicular to the growth direction, from both as-deposited and annealed samples using the identical FEI Helios Nanolab 660™ dual-beam microscope with Ga ions. A standard protocol was employed for specimen shaping, while the final cleaning step was done at 5 kV [37].

Three-dimensional spatially resolved chemical composition investigation at the nanometer scale was carried out by atom-probe tomography using a CAMECA local electrode atom probe (LEAP) 4000X HR. Needle-shaped specimens were evaporated by laser-assisted field evaporation with 10 pJ laser pulse energy, 200 kHz laser pulse frequency, and an average detection rate of 0.5 % at a base temperature of 60 K.

Lamellae for transmission electron microscopy (TEM) were extracted from the mid-thickness region of the thin films, perpendicular to the growth direction, utilizing an FEI Helios Nanolab 660™ dual-beam microscope with Ga ion milling. Final thinning of the TEM lamellae was performed using a Thermo Fisher Scientific Scios 2 (Thermo Fisher Scientific, Waltham, MA, USA) dual-beam microscope at 2 kV. TEM was carried out in a $C_S$-corrected 200 kV Thermo Fisher Themis microscope (Thermo Fisher Scientific, Waltham, MA, USA) with 0.8 Å resolution. Bright field (BF) and high angle annular dark field (HAADF) images were taken, selected area electron diffraction was conducted, and elemental maps were obtained via energy dispersive X-ray spectroscopy in scanning transmission electron microscopy mode.

Nanoindentation hardness and elastic modulus were measured using a ZwickRoell ZHN. Nanoindentation was performed in quasi-continuous stiffness measurement (QCSM) mode using a Berkovich diamond tip (Synton AG, Switzerland) with a maximum load of 100 mN. Analyses of the load-displacement curves were performed according to the method of Oliver and Pharr [38]. Hardness and elastic modulus evaluation followed the procedure described by Fischer-Cripps [39]. The Poisson’s ratio of 0.218, calculated for $V_{0.25}Al_{0.25}N_{0.50}$ [22], was used to compute the elastic modulus. The Poisson’s ratio is assumed to be composition independent.

# Computational Details

The diffusion migration barrier calculations presented in this work are based on the statistical envelope approach introduced previously [28,40]. Migration barriers were evaluated using the cubic B1 structure (space group $Fm\bar{3}m$, NaCl prototype), modeled as a $2 \times 2 \times 2$ supercell containing distinct metal and non-metal sublattices, each comprising 32 atomic sites. To achieve the target compositions of $V_{0.25}Al_{0.25}N_{0.50}$ and $V_{0.25}Al_{0.25}O_{0.125}N_{0.375}$, the metal sublattice was populated with 16 V and 16 Al atoms. For the non-metal sublattice, N and O atoms were distributed over 24 and 8 sites, respectively, in the case of (V,Al)(O,N), while only N occupied the non-metal sublattice in (V,Al)N. Random solid-solution configurations for both systems were generated using the special quasi-random structure (SQS) method [41], ensuring a representative chemical disorder on each sublattice.

DFT calculations were performed to determine equilibrium volumes, lattice parameters, vacancy formation energies ($E_f$), and diffusion migration barriers ($E_b$), using the Vienna *Ab initio* Simulation Package (VASP) [42,43]. The generalized gradient approximation (GGA) with the Perdew–Burke–Ernzerhof (PBE) functional [44] was employed to describe exchange–correlation interactions. Projector augmented-wave (PAW) pseudopotentials [45] were used, treating semi-core states as valence states where applicable, following VASP recommendations. A plane-wave energy cutoff of 500 eV was applied throughout.

Brillouin-zone sampling was tested using $7 \times 7 \times 7$ and $3 \times 3 \times 3$ Monkhorst–Pack *k*-point meshes [46] to assess energy convergence. As the energy difference between the two meshes was negligible, all nudged elastic band (NEB) calculations were performed using the $3 \times 3 \times 3$ *k*-point mesh to reduce computational cost. Methfessel–Paxton smearing [47] with a width of 0.2 eV was applied. Electronic self-consistency cycles and ionic relaxations were converged to $10^{-6}$ eV per supercell, while a total energy convergence criterion of $10^{-4}$ eV per supercell was used for structural optimizations. All calculations were performed in the non-magnetic state.

Equilibrium volumes and lattice parameters were obtained by fitting volume-dependent DFT energies to the Birch–Murnaghan equation of state [48]. For these calculations, cubic B1 symmetry was preserved, while atomic positions were fully relaxed at each fixed volume. $E_f$ were calculated by introducing a single vacancy at each of the 64 atomic sites (32 metal and 32 non-metal sites) independently, using $E_f = E_i - E_0 + \mu_i$, where $E_i$ and $E_0$ are the total energies of the supercell with and without the vacancy, respectively, and $\mu_i$ is the chemical potential of species $i$, taken as the energy per atom of the corresponding element in its stable solid phase.

$E_b$ corresponding to the saddle point along the minimum-energy diffusion pathway, were calculated using the NEB method [49] as implemented in VASP. $E_b$ provides a quantitative measure of the energetic barrier associated with atomic diffusion between neighboring sites. Within the statistical envelope framework, a migrating atom is allowed to move only to a vacant site that was originally occupied by the same atomic species in the parent, vacancy-free supercell. Although this constraint is restrictive, it enables a computationally efficient treatment in which all diffusion paths are derived from a single parent configuration.

As demonstrated in our previous work [50], a supercell containing 64 atomic sites combined with a single-image NEB approach provides sufficient accuracy for diffusion barrier calculations. Accordingly, all simulations in the present study employed a $2 \times 2 \times 2$ supercell of the conventional cubic B1 structure and single-image NEB calculations.

## Results and Discussion

The chemical compositions of the as-deposited and annealed $V_{0.25}Al_{0.25}N_{0.50}$ and $V_{0.24}Al_{0.25}O_{0.11}N_{0.40}$ thin films, as revealed by ToF-ERDA, are provided in Table 1. Within the experimental uncertainty, the V to Al ratios for the as-deposited as well as for annealed thin films are approximately unity.

All investigated nitride films exhibit an average non-metal content exceeding 50 at.% whereby the highest non-metal-to-metal ratio observed is $1.04 \pm 0.07$. The oxygen concentration in all nitride films, both before and after annealing, lies between 1.3 and $1.5 \pm 0.1$ at. %, indicating that the oxygen is incorporated from residual gas during growth [51] or during atmosphere exposure [52], rather than during annealing.

All oxynitride films investigated exhibit an oxygen concentration ranging from 10.7 to $11.2 \pm 0.4$ at.%, with an average non-metal content exceeding 50 at.%. The highest observed non-metal-to-metal ratio is $1.07 \pm 0.08$, indicating a non-metal-rich composition. This non-metal overstoichiometry suggests the presence of metal vacancies to maintain charge neutrality, consistent with previous findings [53,54]. Similar to the nitride films, the oxynitride films retain their as-deposited composition throughout annealing, as no evidence for impurity incorporation during vacuum annealing was obtained.

| $V_{0.25}Al_{0.25}N_{0.50}$ annealing temperature (°C) | V (at. %) | Al (at. %) | V + Al (at. %) | O (at. %) | N (at. %) | O + N (at. %) | (O + N) / (V + Al) |
| --- | --- | --- | --- | --- | --- | --- | --- |
| as-deposited | 24.5 ± 0.8 | 24.5 ± 0.8 | 49.0 ± 1.6 | 1.5 ± 0.1 | 49.5 ± 1.5 | 51.0 ± 1.6 | 1.04 ± 0.07 |
| 600 | 24.9 ± 0.8 | 24.4 ± 0.8 | 49.4 ± 1.6 | 1.4 ± 0.1 | 49.3 ± 1.5 | 50.7 ± 1.6 | 1.03 ± 0.06 |
| 700 | 24.6 ± 0.8 | 24.4 ± 0.8 | 49.0 ± 1.6 | 1.4 ± 0.1 | 49.6 ± 1.5 | 51.0 ± 1.6 | 1.04 ± 0.07 |
| 800 | 25.0 ± 0.8 | 24.3 ± 0.8 | 49.3 ± 1.6 | 1.4 ± 0.1 | 49.3 ± 1.5 | 50.7 ± 1.6 | 1.03 ± 0.07 |
| 900 | 24.7 ± 0.8 | 24.4 ± 0.8 | 49.1 ± 1.6 | 1.3 ± 0.1 | 49.6 ± 1.5 | 50.9 ± 1.6 | 1.04 ± 0.07 |
| 950 | 25.0 ± 0.8 | 24.4 ± 0.8 | 49.4 ± 1.6 | 1.5 ± 0.1 | 49.1 ± 1.5 | 50.6 ± 1.6 | 1.02 ± 0.07 |

| $V_{0.24}Al_{0.25}O_{0.11}N_{0.40}$ annealing temperature (°C) | V (at. %) | Al (at. %) | V + Al (at. %) | O (at. %) | N (at. %) | O + N (at. %) | (O + N) / (V + Al) |
| --- | --- | --- | --- | --- | --- | --- | --- |
| as-deposited | 24.3 ± 0.8 | 24.5 ± 0.8 | 48.8 ± 1.6 | 10.9 ± 0.4 | 40.3 ± 1.2 | 51.2 ± 1.6 | 1.05 ± 0.07 |
| 800 | 24.7 ± 0.8 | 24.0 ± 0.8 | 48.6 ± 1.6 | 10.2 ± 0.3 | 41.1 ± 1.3 | 51.4 ± 1.6 | 1.06 ± 0.07 |
| 900 | 24.7 ± 0.8 | 23.7 ± 0.8 | 48.4 ± 1.6 | 10.8 ± 0.4 | 40.8 ± 1.2 | 51.6 ± 1.6 | 1.07 ± 0.08 |
| 1000 | 24.5 ± 0.8 | 23.8 ± 0.8 | 48.3 ± 1.6 | 11.1 ± 0.4 | 40.6 ± 1.2 | 51.7 ± 1.6 | 1.07 ± 0.07 |
| 1100 | 24.2 ± 0.8 | 24.3 ± 0.8 | 48.6 ± 1.6 | 11.2 ± 0.4 | 40.3 ± 1.2 | 51.4 ± 1.6 | 1.06 ± 0.07 |
| 1200 | 25.1 ± 0.8 | 24.0 ± 0.8 | 49.1 ± 1.6 | 10.7 ± 0.4 | 40.2 ± 1.2 | 50.9 ± 1.6 | 1.04 ± 0.07 |
| 1300 | 25.1 ± 0.8 | 23.8 ± 0.8 | 48.8 ± 1.6 | 10.8 ± 0.4 | 40.3 ± 1.2 | 51.2 ± 1.6 | 1.05 ± 0.07 |

Table 1: Chemical composition of the as-deposited and annealed $V_{0.25}Al_{0.25}N_{0.50}$ and $V_{0.24}Al_{0.25}O_{0.11}N_{0.40}$ films as measured by ERDA-ToF.

X-ray diffraction patterns obtained in Bragg-Brentano configuration for the as-deposited and annealed $V_{0.25}Al_{0.25}N_{0.50}$ and $V_{0.24}Al_{0.25}O_{0.11}N_{0.40}$ films are depicted in Figure 1. The formation of a cubic B1 structure (labeled c-$V_{0.25}Al_{0.25}N_{0.50}$) with a preferred (111) orientation is observed for the as-deposited $V_{0.25}Al_{0.25}N_{0.50}$, see Figure 1a). Additional peaks labeled c-$K_\beta$ indicate cubic B1 structure diffraction peaks originating from residual Cu $K_\beta$ radiation that was not completely filtered out. A weak reflection assigned to tetragonal $Al_3V$ (labeled t-$Al_3V$) is attributed to the metallic interlayer formed during the initial stage of deposition in the absence of reactive gas, see experimental details. Following annealing, all $V_{0.25}Al_{0.25}N_{0.50}$ thin films retained cubic B1 structure. The emergence of a diffraction signal at approximately 36 ° in $V_{0.25}Al_{0.25}N_{0.50}$ annealed at 900 °C and 950 °C indicates the presence of hexagonal B4 AlN (labeled h-AlN), implying the onset of hexagonal B4 AlN phase formation below 900 °C. This observation is consistent with previous reports for $V_{0.31}Al_{0.18}N_{0.51}$, where the presence of the hexagonal B4 AlN was detected after annealing at 800 °C [24]. The 1.2 % lattice mismatch between cubic B1 VN and cubic B1 AlN leads to diffraction peak broadening during spinodal decomposition. In $V_{0.25}Al_{0.25}N_{0.50}$, diffraction peak broadening is observed between 800 and 900 °C, see Figure 1c), indicating the onset of spinodal decomposition within this temperature range. This temperature interval is in rather good agreement with the onset temperature of 700 °C determined for $V_{0.31}Al_{0.18}N_{0.51}$ by TEM and APT [24]. The evolution of the lattice parameter determined from (111) and (222) diffraction signals is shown in Figure 1d). For as-deposited $V_{0.25}Al_{0.25}N_{0.50}$, the experimental lattice parameter exceeds the DFT-calculated value by approximately 1.4 %. This difference is likely due to the combined effects of stress [21] and defects [53] in the synthesized structure. During annealing, a sharp decrease in lattice parameter is observed between 800 and 900 °C, concurrent with the onset of spinodal decomposition and the formation of hexagonal B4 AlN. After annealing at 950 °C, the lattice parameter differs by only 0.1 % from the theoretical value. This decrease is most likely due to stress relaxation and defect annihilation, given that the chemical composition remains unchanged after annealing, see Table 1. However, the film texture prevents a meaningful quantification of the stress state.

The diffraction patterns of the as-deposited and annealed $V_{0.24}Al_{0.25}O_{0.11}N_{0.40}$ films reveal exceptional thermal stability, see Figure 1b). Even after annealing at 1300 °C, the $V_{0.24}Al_{0.25}O_{0.11}N_{0.40}$ film retains its single-phase cubic B1 structure, with no detectable evidence of secondary phase formation. Moreover, no diffraction peak broadening is detected for $V_{0.24}Al_{0.25}O_{0.11}N_{0.40}$ films, see Figure 1c), consistent with the absence of decomposition. The experimentally obtained lattice parameters of the as-deposited and annealed $V_{0.24}Al_{0.25}O_{0.11}N_{0.40}$ films, see Figure 1d), deviate by only 0.4 to 0.9 % from the DFT-predicted value.. According to Paier *et al.* [55], deviations of this magnitude are in line with the exchange-correlation functionals used here, indicating very good agreement between theory and experiment.

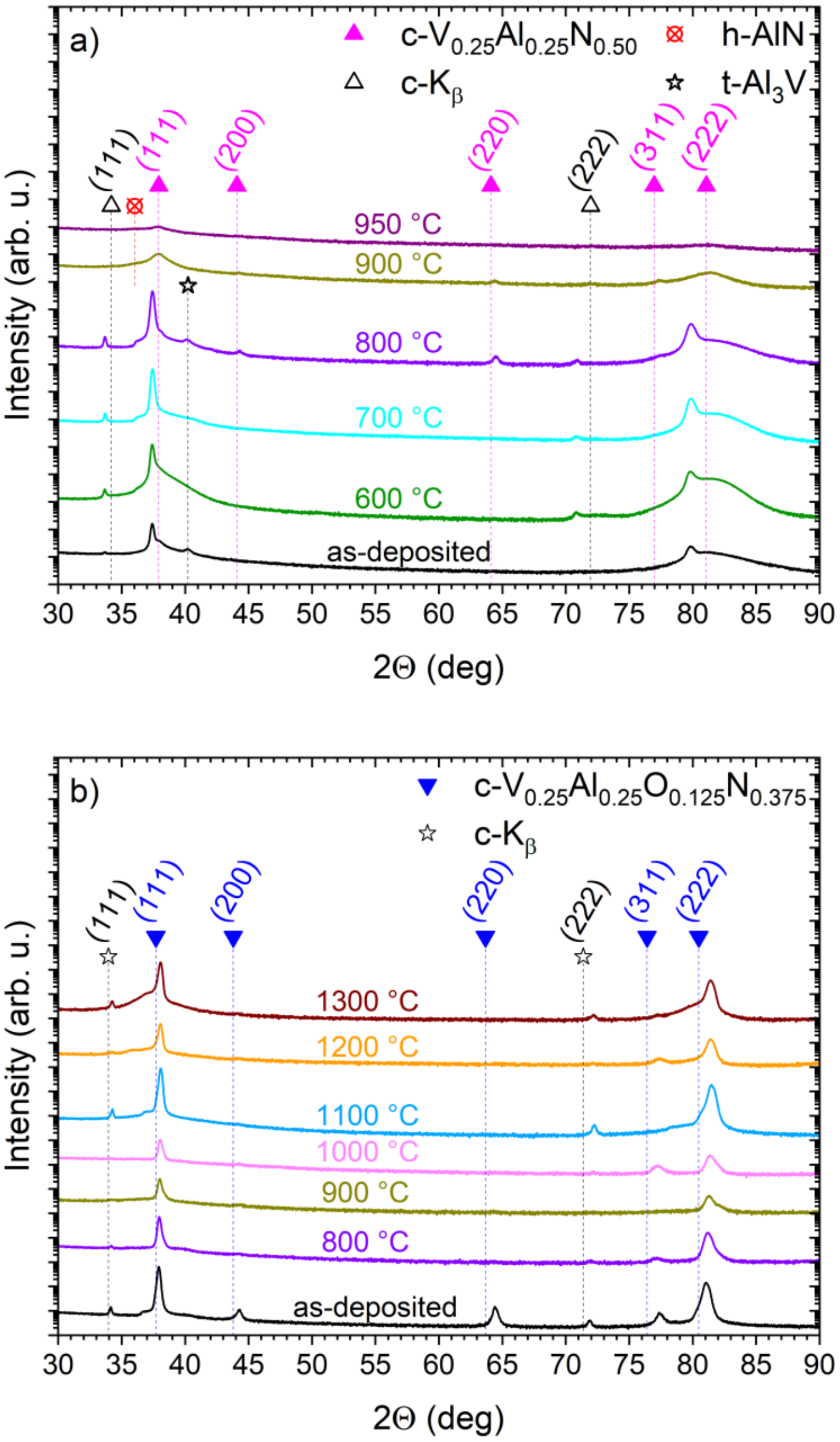

a)
c-$V_{0.25}Al_{0.25}N_{0.50}$
h-AlN
c-$K_β$
t-$Al_3V$
(111)
(111)
(200)
(220)
(222)
(311)
(222)
950 °C
900 °C
800 °C
700 °C
600 °C
as-deposited
Intensity (arb. u.)
30 35 40 45 50 55 60 65 70 75 80 85 90
2Θ (deg)
b)
c-$V_{0.25}Al_{0.25}O_{0.125}N_{0.375}$
c-$K_β$
(111)
(111)
(200)
(220)
(222)
(311)
(222)
1300 °C
1200 °C
1100 °C
1000 °C
900 °C
800 °C
as-deposited
Intensity (arb. u.)
30 35 40 45 50 55 60 65 70 75 80 85 90
2Θ (deg)

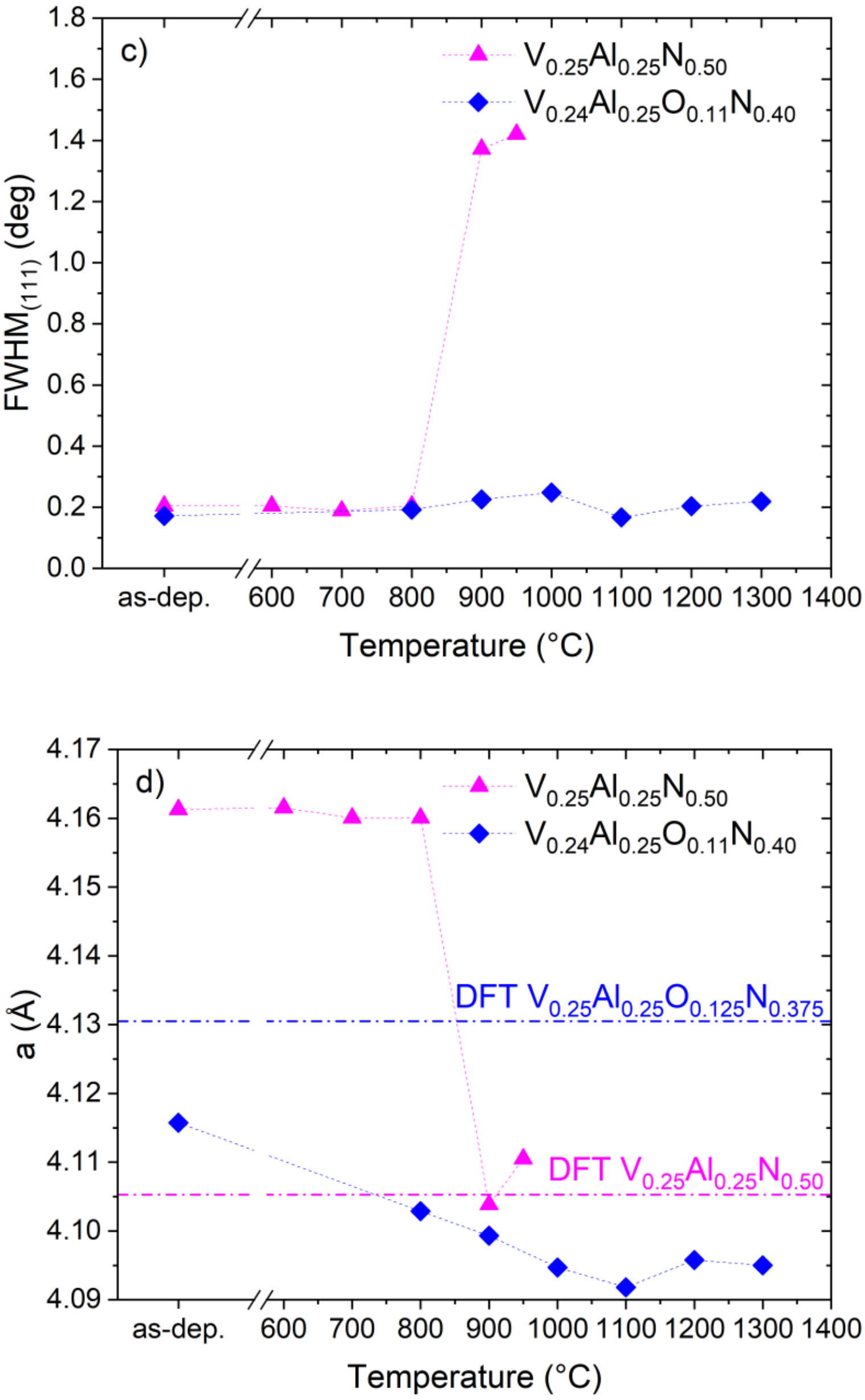

Figure 1: X-ray diffraction patterns of as-deposited and annealed $V_{0.25}Al_{0.25}N_{0.50}$ a), $V_{0.24}Al_{0.25}O_{0.11}N_{0.40}$ b), FWHM of (111) peak c) and lattice parameter calculated from (111) and (222) peak positions d) thin films. The peak positions and lattice parameters of the c-$V_{0.25}Al_{0.25}N_{0.50}$ and c-$V_{0.25}Al_{0.25}O_{0.125}N_{0.375}$ were calculated by DFT for stress-free and defect-free structures. Diffraction signals labeled c-$K_{\beta}$ originate from residual Cu $K_{\beta}$ radiation.

HAADF cross-section micrographs of the as-deposited and selected annealed $V_{0.25}Al_{0.25}N_{0.50}$ and $V_{0.24}Al_{0.25}O_{0.11}N_{0.40}$ films are presented in Figure 2. All films exhibit a fine columnar structure. The $V_{0.25}Al_{0.25}N_{0.50}$ film in the as-deposited state and after annealing at 800 °C shows no discernible morphological differences. The image contrast of $V_{0.25}Al_{0.25}N_{0.50}$ annealed at 900 °C reveals segregations along the columnar grain boundaries, which are distinctly visible in the high-magnification image, see Figure 2f). The as-deposited $V_{0.24}Al_{0.25}O_{0.11}N_{0.40}$ shows no discernible differences compared to $V_{0.25}Al_{0.25}N_{0.50}$ either in the as-deposited state or after annealing at 800 °C. The $V_{0.24}Al_{0.25}O_{0.11}N_{0.40}$ film annealed at 1200 °C exhibits distinct contrast variations, clearly observable in Figure 2k), indicating the segregation of light and heavy elements within the near-surface grains. The $V_{0.24}Al_{0.25}O_{0.11}N_{0.40}$ annealed at 1300 °C shows evidence for the onset of surface deterioration, see Figure 2l).

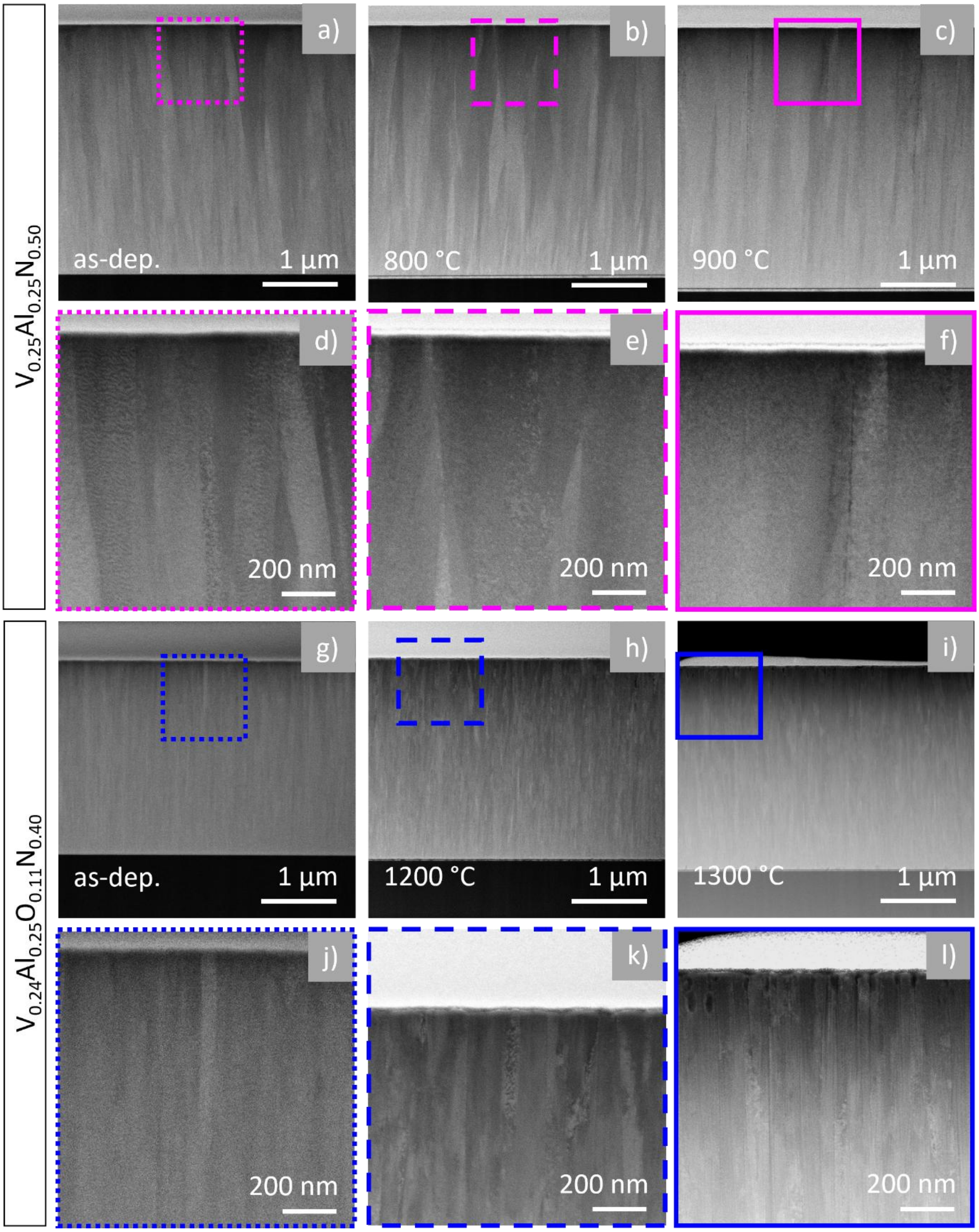

Figure 2: Selected HAADF cross-section images of $V_{0.25}Al_{0.25}N_{0.50}$ and $V_{0.24}Al_{0.25}O_{0.11}N_{0.40}$. $V_{0.25}Al_{0.25}N_{0.50}$ in the as-deposited state and annealed at 800 and 900 °C are shown in a), b), and c), respectively, with corresponding detailed micrographs shown in d), e), and f). $V_{0.24}Al_{0.25}O_{0.11}N_{0.40}$ in the as-deposited state and annealed at 1200 and 1300 °C are shown in g), h), and i), respectively, with corresponding detailed micrographs shown in j), k), and l).

Annealing-induced changes in V, Al, and O reconstructions of the $V_{0.25}Al_{0.25}N_{0.50}$ and $V_{0.24}Al_{0.25}O_{0.11}N_{0.40}$ APT specimens and local chemical composition profiles extracted from the cylindrical regions of interest are shown in Figure 3. A close to homogeneous elemental distribution is observed in the as-deposited $V_{0.25}Al_{0.25}N_{0.50}$ sample and after annealing to 600 °C, as illustrated in Figures 3a) and b). After annealing of $V_{0.25}Al_{0.25}N_{0.50}$ to 700 and 800 °C, APT reveals the formation of Al-enriched (V-depleted) regions with a size up to 2 and 7 nm, respectively. These regions are likely located at grain boundaries, as evident in both the Al reconstruction and the corresponding chemical composition profile (700 and 800 °C), see Figures 3c) and d). Further increase of the annealing temperature to 900 °C leads to pronounced decomposition as witnessed by the anticorrelated V and Al concentration profiles shown in Figure 3e). From comparing the 800 and 900 °C composition profiles, it is evident that the volume fractions of Al-rich and V-rich regions are growing at the expense of the cubic B1 VAlN matrix. The size of these regions is up to 13 nm. This observation is in line with the sudden diffraction peak broadening observed for $V_{0.25}Al_{0.25}N_{0.50}$ annealed at 900 °C, see Figure 1a) and b), as well as the corresponding contrast change at the grain boundaries noted in the detailed HAADF image for the same film, see Figure 2c) and f).

The detected oxygen impurity distribution of on average 1.4 to 2.1 at. % within the nitride thin films is consistent with ERDA data, see Table 1, and shows no dependence on the Al or V concentration distributions.

In the as-deposited $V_{0.24}Al_{0.25}O_{0.11}N_{0.40}$ sample, the formation of Al- and V-rich regions with up to 3 nm in size is clearly observed, see Figure 3f). Increasing the annealing temperature of $V_{0.24}Al_{0.25}O_{0.11}N_{0.40}$ up to 1100 °C yields in growth of the Al-rich regions up to 5 nm, see Figures 3g)–i), which is similar to the segregation size observed in $V_{0.25}Al_{0.25}N_{0.50}$ at 800 °C. Finally, annealing to 1300 °C, see Figure 3j), results in a decomposition extent that is comparable to 900 °C for the $V_{0.25}Al_{0.25}N_{0.50}$ film. O-rich regions are highlighted by iso concentration surfaces and correspond to amorphous intergranular walls as identified by TEM in the following section. Consequently, the O content increases locally from approximately 10 at. % in the grains up to approximately 23 at. % at these amorphous intergranular walls.

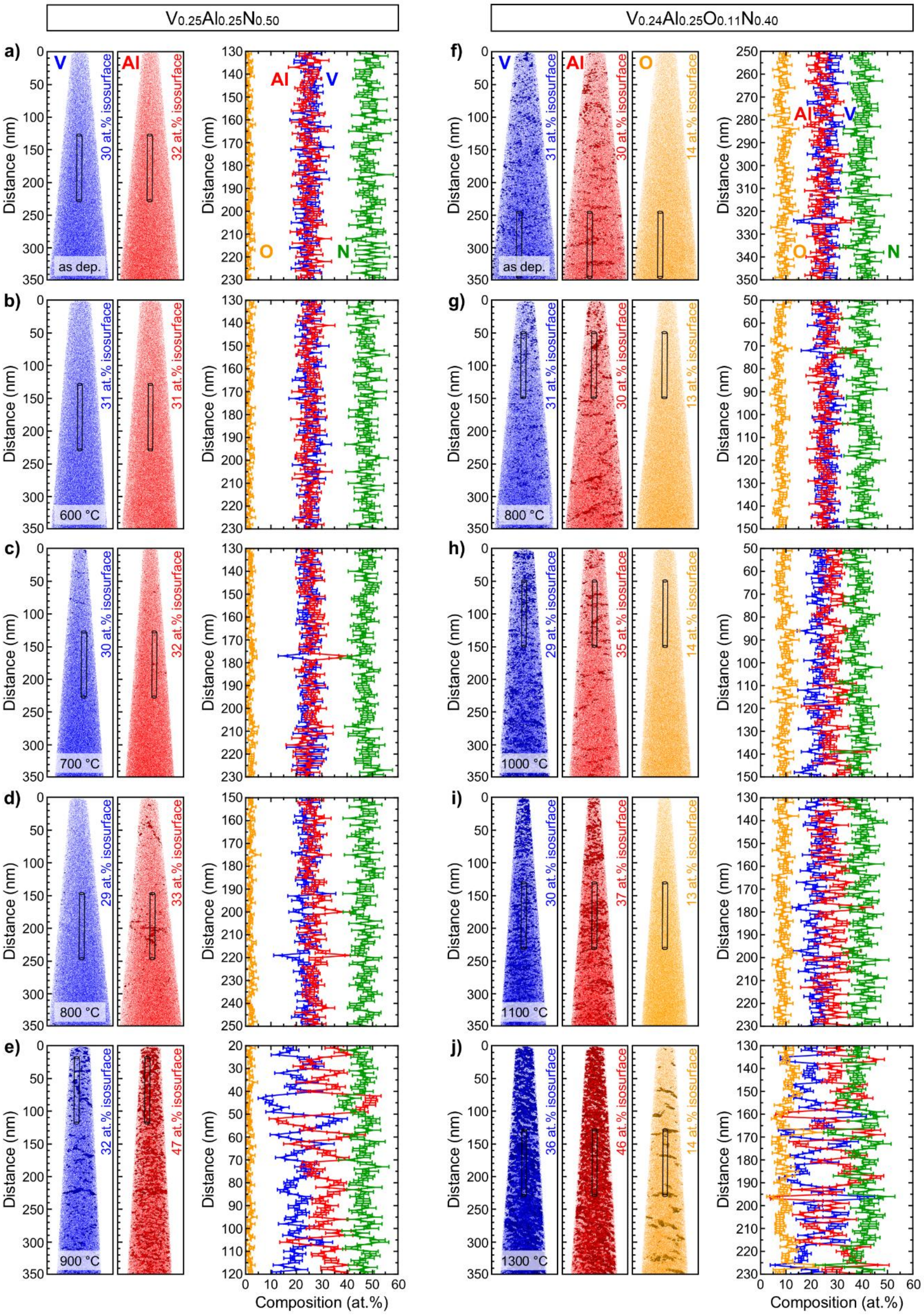

$V_{0.25}Al_{0.25}N_{0.50}$
$V_{0.24}Al_{0.25}O_{0.11}N_{0.40}$
Distance (nm)
Composition (at.%)
a) as dep.
V 30 at.% isosurface
Al 32 at.% isosurface
Al V O N
b) 600 °C
31 at.% isosurface
31 at.% isosurface
c) 700 °C
30 at.% isosurface
32 at.% isosurface
d) 800 °C
29 at.% isosurface
33 at.% isosurface
e) 900 °C
32 at.% isosurface
47 at.% isosurface
f) as dep.
V 31 at.% isosurface
Al 30 at.% isosurface
O 14 at.% isosurface
Al V O N
g) 800 °C
31 at.% isosurface
30 at.% isosurface
13 at.% isosurface
h) 1000 °C
29 at.% isosurface
35 at.% isosurface
14 at.% isosurface
i) 1100 °C
30 at.% isosurface
37 at.% isosurface
13 at.% isosurface
j) 1300 °C
36 at.% isosurface
46 at.% isosurface
14 at.% isosurface

Figure 3: APT reconstructions of V, Al, and O atomic positions and the chemical composition profiles from the 100 nm long cylinders indicated in reconstructed tips (plan-view). $V_{0.25}Al_{0.25}N_{0.50}$ in the as-deposited state and annealed at 600, 700, 800, and 900 °C are shown in a), b), c), d), and e), respectively. $V_{0.24}Al_{0.25}O_{0.11}N_{0.40}$ in the as-deposited state and annealed at 800, 1000, 1100, and 1300 °C are depicted in f), g), h), i), and j), respectively.

The structure and local chemical composition of the as-deposited and selected annealed nitride and oxynitride thin films analyzed by TEM and EDX mapping are presented in Figure 4. The BF image in Figure 4a) shows that the as-deposited $V_{0.25}Al_{0.25}N_{0.50}$ thin film exhibits a dense microstructure. Electron diffraction confirms the formation of a single-phase metastable cubic B1 solid solution, as shown in Figure 4b), as well as a pronounced (111) texture with a very strong in-plane orientation relation between the crystalline columns. The SAED pattern, also shown in Figure 4b), closely resembles that of a single crystal. The HAADF image and corresponding elemental maps in Figure 4c) reveal a homogeneous distribution of elements throughout the $V_{0.25}Al_{0.25}N_{0.50}$ film.

$V_{0.25}Al_{0.25}N_{0.50}$ annealed at 900 °C exhibits a microstructure similar to that of the as-deposited film, see Figure 4d). However, an additional diffraction spot with a lattice spacing of ~2.68 Å is observed, which is attributed to the (100) plane of hexagonal B4 AlN, see Figure 4e). The HAADF image and corresponding elemental maps, shown in Figure 4f), reveal the formation of Al-rich regions. Aluminum diffuses out of the grains and accumulates at grain boundaries and triple junctions, as indicated by the white arrows in Figures 4d) and f).

These regions are likely to act as precursors for the formation of the hexagonal B4 phase, which is consistent with observations reported by Hans et al. [24] for $V_{0.31}Al_{0.18}N_{0.51}$ thin films. Adjacent to the Al-rich zones, EDX reveals concurrent Al depletion and corresponding vanadium enrichment, see Figure 4f), which is in agreement with the chemical composition profiles obtained by APT.

The BF image shown in Supplementary Material in Figure *S1-1* reveals crack formation in $V_{0.25}Al_{0.25}N_{0.50}$ after annealing at 950 °C. Annealing at temperatures above 950 °C led to delamination of the nitride films, likely triggered by the thermally induced crack formation. Similar to the as-deposited $V_{0.25}Al_{0.25}N_{0.50}$ film, the as-deposited $V_{0.24}Al_{0.25}O_{0.11}N_{0.40}$ film, shown in Figure 4g), exhibits a dense microstructure. The film crystallizes in an cubic B1 structure, displaying a strong (111) texture with complete in-plane randomness, as shown by the SAED pattern in Figure 4h). The presence of a weak (111) signal suggests a minor fraction of non-(111) textured grains.. No evidence for the formation of the hexagonal B4 phase was obtained. The HAADF image and EDX elemental maps of the as-deposited $V_{0.24}Al_{0.25}O_{0.11}N_{0.40}$ film, presented in Figure 4i), indicate an inhomogeneous distribution of Al and V, consistent with the reconstructed Al tip shown in Figure 3f). Figure 4j) shows a BF image of $V_{0.24}Al_{0.25}O_{0.11}N_{0.40}$ annealed at 1300 °C. Compared to the as-deposited oxynitride film, annealing leads to the formation of Al- and O-enriched, approximately 2 nm-wide amorphous intergranular walls. The electron diffraction data in Figure 4k) confirms the retention of the cubic B1 phase, with no evidence of hexagonal B4 phase formation. Hence, the thermal stability of $V_{0.24}Al_{0.25}O_{0.11}N_{0.40}$ is enhanced by at least 400 °C compared to $V_{0.25}Al_{0.25}N_{0.50}$. In comparison with as-deposited $V_{0.24}Al_{0.25}O_{0.11}N_{0.40}$, the annealed thin film maintains in-plane randomness. The HAADF image and EDX elemental maps in Figure 4l) reveal Al segregation at grain boundaries, accompanied by an increased oxygen concentration in these regions, which is consistent with APT observation. Additionally, separation of Al and V within grains is observed on a length scale of approximately 5 nm, likely driven by spinodal decomposition [24,27].

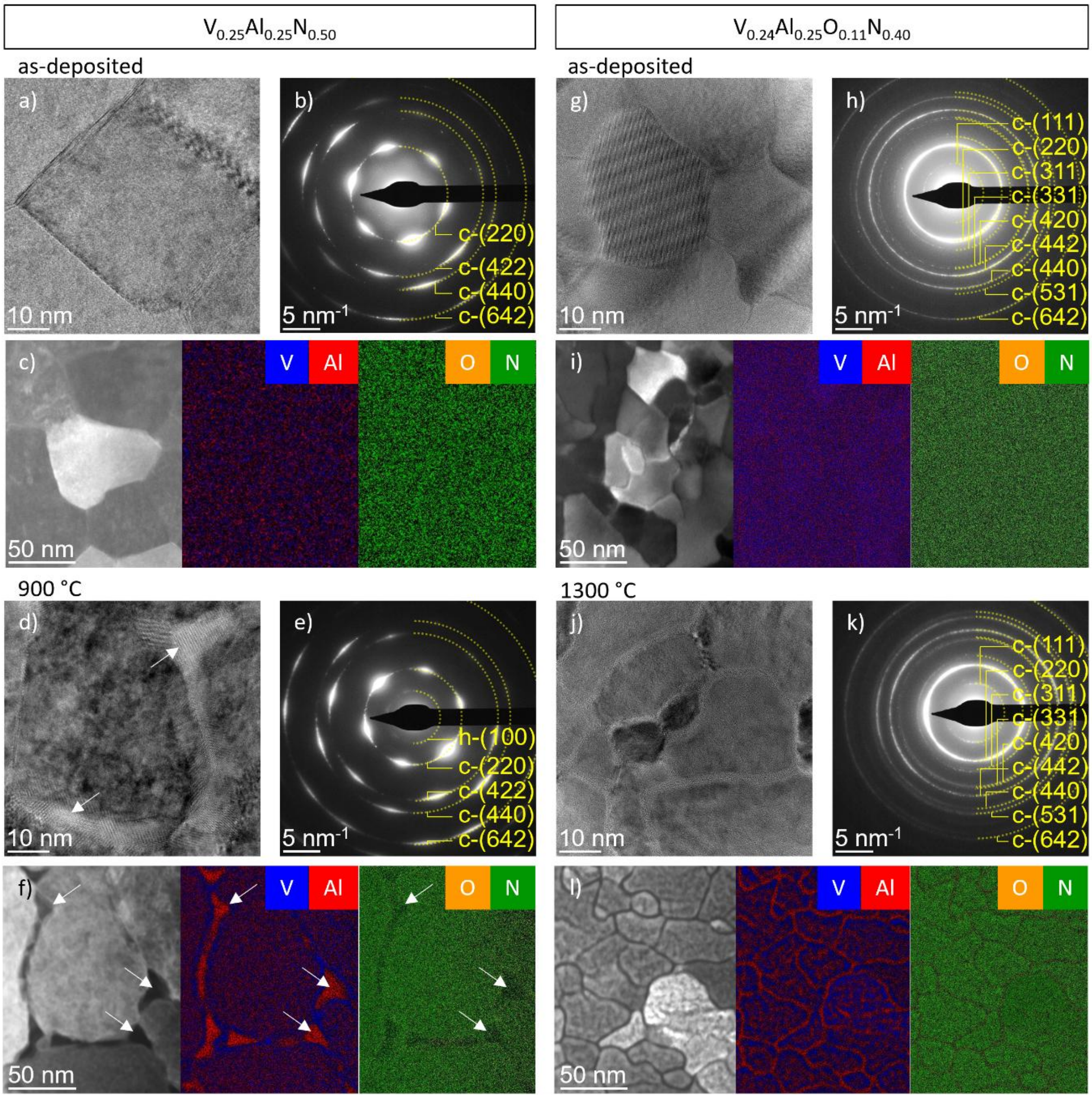

Figure 4: Structure and local chemical composition of the as-deposited and selected annealed $V_{0.25}Al_{0.25}N_{0.50}$ and $V_{0.24}Al_{0.25}O_{0.11}N_{0.40}$. As-deposited $V_{0.25}Al_{0.25}N_{0.50}$ BF image a). As-deposited $V_{0.25}Al_{0.25}N_{0.50}$ SAED pattern b). As-deposited $V_{0.25}Al_{0.25}N_{0.50}$ HAADF and EDX elemental maps c). $V_{0.25}Al_{0.25}N_{0.50}$ annealed at 900 °C BF image d) (white arrows mark the hexagonal B4 phase). $V_{0.25}Al_{0.25}N_{0.50}$ annealed at 900 °C SAED pattern e). $V_{0.25}Al_{0.25}N_{0.50}$ annealed at 900 °C HAADF and EDX elemental maps f)

(white arrows mark the hexagonal B4 phase). As-deposited $V_{0.24}Al_{0.25}O_{0.11}N_{0.40}$ BF image g). As-deposited $V_{0.24}Al_{0.25}O_{0.11}N_{0.40}$ SAED pattern h). As-deposited $V_{0.24}Al_{0.25}O_{0.11}N_{0.40}$ HAADF and EDX elemental maps i). $V_{0.24}Al_{0.25}O_{0.11}N_{0.40}$ annealed at 1300 °C BF image j). $V_{0.24}Al_{0.25}O_{0.11}N_{0.40}$ annealed at 1300 °C SAED pattern k). $V_{0.24}Al_{0.25}O_{0.11}N_{0.40}$ annealed at 1300 °C HAADF and EDX elemental maps l).

In Figure 5, individual computed vacancy formation energy values ($E_f$) and diffusion migration energy values ($E_b$) are displayed versus the Al fraction in the local chemical environment ($\zeta_{Al}$). For the cubic B1 structure, a particular lattice site is characterized by a local environment comprised of first nearest neighbors (1NN) and second nearest neighbors (2NN). The Al fraction for a particular site is defined as the total number of Al atoms divided by 12 for metal sites (considering 2NN) and 6 for non-metal sites (considering 1NN).

The non-metal sublattice in the $V_{0.25}Al_{0.25}N_{0.50}$ system is occupied only by N atoms; thus, permutations of N atoms on the non-metal sublattice are configurationally equivalent. In contrast, the presence of O and N on the non-metal sublattice in $V_{0.25}Al_{0.25}O_{0.125}N_{0.375}$ results in distinct local configurations. Hence, it is not meaningful to investigate $E_b$ and $E_f$ as a function of N fraction in $V_{0.25}Al_{0.25}N_{0.50}$. For the $V_{0.25}Al_{0.25}O_{0.125}N_{0.375}$ system, energies plotted as a function of O fraction in the local environment ($\zeta_O$) are provided in the Supplementary Material, *Figure S2-1*. $\zeta_O$ is defined as the total number of O atoms divided by 12 for non-metal sites (considering 2NN) and 6 for metal sites (considering 1NN).

Figure 5a) displays the individual and averaged $E_b$ values for V, Al, and N in $V_{0.25}Al_{0.25}N_{0.50}$ as a function of $\zeta_{Al}$. Initiating decomposition in a fully occupied metal sublattice requires the concurrent migration of both V and Al atoms, which necessitates overcoming a V diffusion migration barrier of at least 2.35 eV/atom at $\zeta_{Al}$ = 0.58, whereby Al diffusion is already initiated. The corresponding individual $E_f$ are shown in Figure 5b). Diffusion mediated decomposition in a fully populated metal sublattice requires the formation of metal vacancies prior to migration. The minimum $E_f$ for V, corresponding to the chemical environment exhibiting the lowest $E_b$ at $\zeta_{Al}$ = 0.58, amounts to 1.82 eV/atom. As at least 2.35 eV/atom at $\zeta_{Al}$ = 0.58 for migration is required, multiple V vacancies are thermally produced before migration is initiated. The individual diffusion activation energy ($E_a$) is given by the sum $E_a = E_b + E_f$. Notably, the lowest individual $E_a$ does not coincide with the local chemical environment exhibiting the lowest individual $E_f$ ($\zeta_{Al}$ = 0.25), but instead occurs at $\zeta_{Al}$ = 0.58, where the individual $E_a$ for V reaches $E_a = E_b + E_f$ = 2.35 eV/atom + 1.82 eV/atom = 4.17 eV/atom. Following the procedure described above, the average minimum $E_a$ of 4.52 ± 0.25 eV/atom, was calculated by averaging the three lowest individual $E_b$ for V (2.63 ± 0.24 eV/atom, see Figure 5 a)) and the three lowest individual $E_f$ values (1.89 ± 0.06 eV/atom, see Figure 5 b)) at $\zeta_{Al}$ = 0.58. The rationale is that multiple vacancy formation and atomic diffusion pathways are likely activated simultaneously. Accordingly, the numerical example presented here considers the three lowest-energy vacancy formation and diffusion pathways from the corresponding energy distributions for the chemical environment that yields the average minimum $E_a$. The necessary requirements for decomposition of $V_{0.25}Al_{0.25}N_{0.50}$ are therefore twofold: first, the formation of vacancies on the metal sublattice; and second, the concurrent mobility of Al and V, which enables the formation of Al-enriched regions via diffusion, ultimately leading to the experimentally observed hexagonal B4 AlN phase, see Figure 4e). For decomposition to occur in $V_{0.25}Al_{0.25}O_{0.125}N_{0.375}$, the two necessary requirements for decomposition to occur in $V_{0.25}Al_{0.25}N_{0.50}$ have to be met, as well as the requirement of mobility in the non-metal sublattice, as the oxygen solubility of the hexagonal B4 AlN phase is small.

Figure 5c) presents the individual and averaged $E_b$ values for V, Al, O, and N in $V_{0.25}Al_{0.25}O_{0.125}N_{0.375}$ as a function of $\zeta_{Al}$. Although metal vacancies are expected on the metal sublattice due to charge-neutrality constraints [28,53,54], they are omitted in the configurations utilized in our DFT calculation, to enable direct comparability to the nitride data in Figure 5a) and b). As discussed for the nitride above, decomposition can only occur in a fully occupied metal sublattice when both Al and V are mobile, corresponding to a minimum $E_b$ of 0.39 eV/atom at $\zeta_{Al} = 0.50$. As metal vacancies exist on the metal sublattice due to charge-neutrality constraints [28,53,54], mobility on the metal sublattice is, consistent with experiments, see Figure 3f), initiated at lower temperatures as in the nitride coating. By the same rationale, decomposition can only occur in a fully occupied non-metal sublattice, if mobility of both non-metals is enabled and non-metal vacancies have been formed.

While the minimum $E_b$ for concurrent N and O mobility is 1.28 eV/atom at $\zeta_{Al} = 0.67$, the corresponding minimum non-metal $E_f$ is 3.43 eV/atom, resulting in an $E_a$ of 4.71 eV/atom. Following the procedure described above for $V_{0.25}Al_{0.25}N_{0.50}$, the average minimum $E_a$ of $6.95 \pm 1.50$ eV/atom was calculated by averaging the three lowest individual $E_b$ for N ($1.93 \pm 0.61$ eV/atom, see Figure 5 c)) and the three lowest individual $E_f$ values ($5.02 \pm 1.37$ eV/atom, see Figure 5 d)) at $\zeta_{Al} = 0.67$. Again, the rationale is that multiple vacancy formation and atomic diffusion pathways are likely activated simultaneously. Accordingly, the numerical example presented here considers the three lowest-energy vacancy formation and diffusion pathways from the corresponding energy distributions for the chemical environment that yields the average minimum $E_a$ on the non-metal sublattice.

Comparing the predicted average minimum $E_a$, and thus decomposition, of metastable $V_{0.25}Al_{0.25}O_{0.125}N_{0.375}$ with $E_a = 6.95 \pm 1.50$ eV/atom to $V_{0.25}Al_{0.25}N_{0.50}$ with $E_a = 4.52 \pm 0.25$ eV/atom with the thermal stability limits determined with SAED demonstrates that the tremendous stability enhancement of the oxynitride relative to the nitride is quantitatively consistent with the predicted chemical-environment-dependent $E_f$ and $E_b$. Hence, the exceptionally high $E_f$ for oxygen constitutes the rate-limiting step for atomic transport on the non-metal sublattice. Correlating these predictions with spatially resolved compositional and structural analyses further reveals that the markedly enhanced thermal stability of $V_{0.24}Al_{0.25}O_{0.11}N_{0.40}$, compared with $V_{0.25}Al_{0.25}N_{0.50}$ originates from kinetically constrained decomposition, ultimately caused by the exceptionally high oxygen O $E_f$ together with the necessity of oxygen mobility to enable the formation of the hexagonal B4 phase.

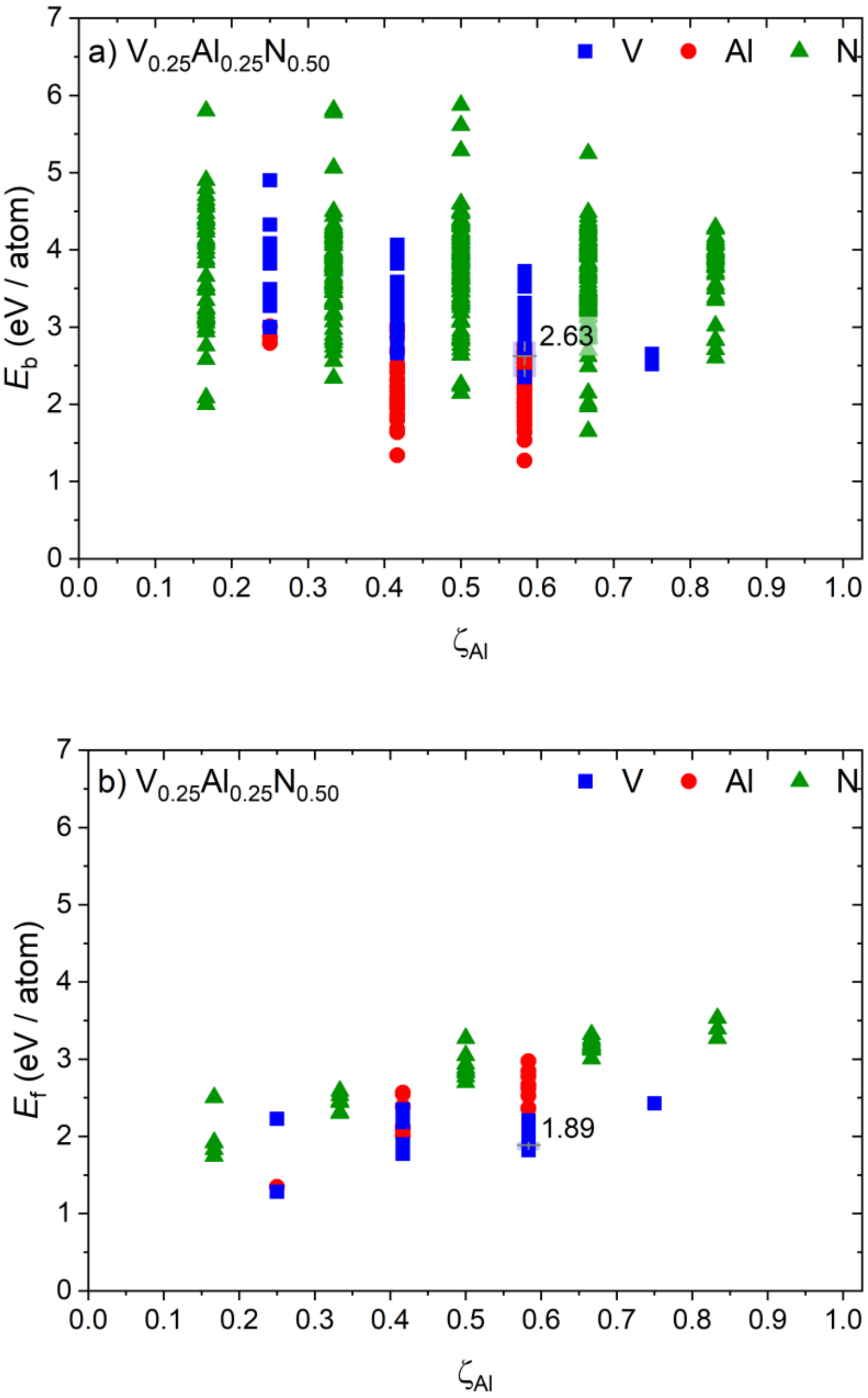

a) $V_{0.25}Al_{0.25}N_{0.50}$
V
Al
N
$E_b$ (eV / atom)
0 1 2 3 4 5 6 7
2.63
0.0 0.1 0.2 0.3 0.4 0.5 0.6 0.7 0.8 0.9 1.0
$\zeta_{Al}$
b) $V_{0.25}Al_{0.25}N_{0.50}$
V
Al
N
$E_f$ (eV / atom)
0 1 2 3 4 5 6 7
1.89
0.0 0.1 0.2 0.3 0.4 0.5 0.6 0.7 0.8 0.9 1.0
$\zeta_{Al}$

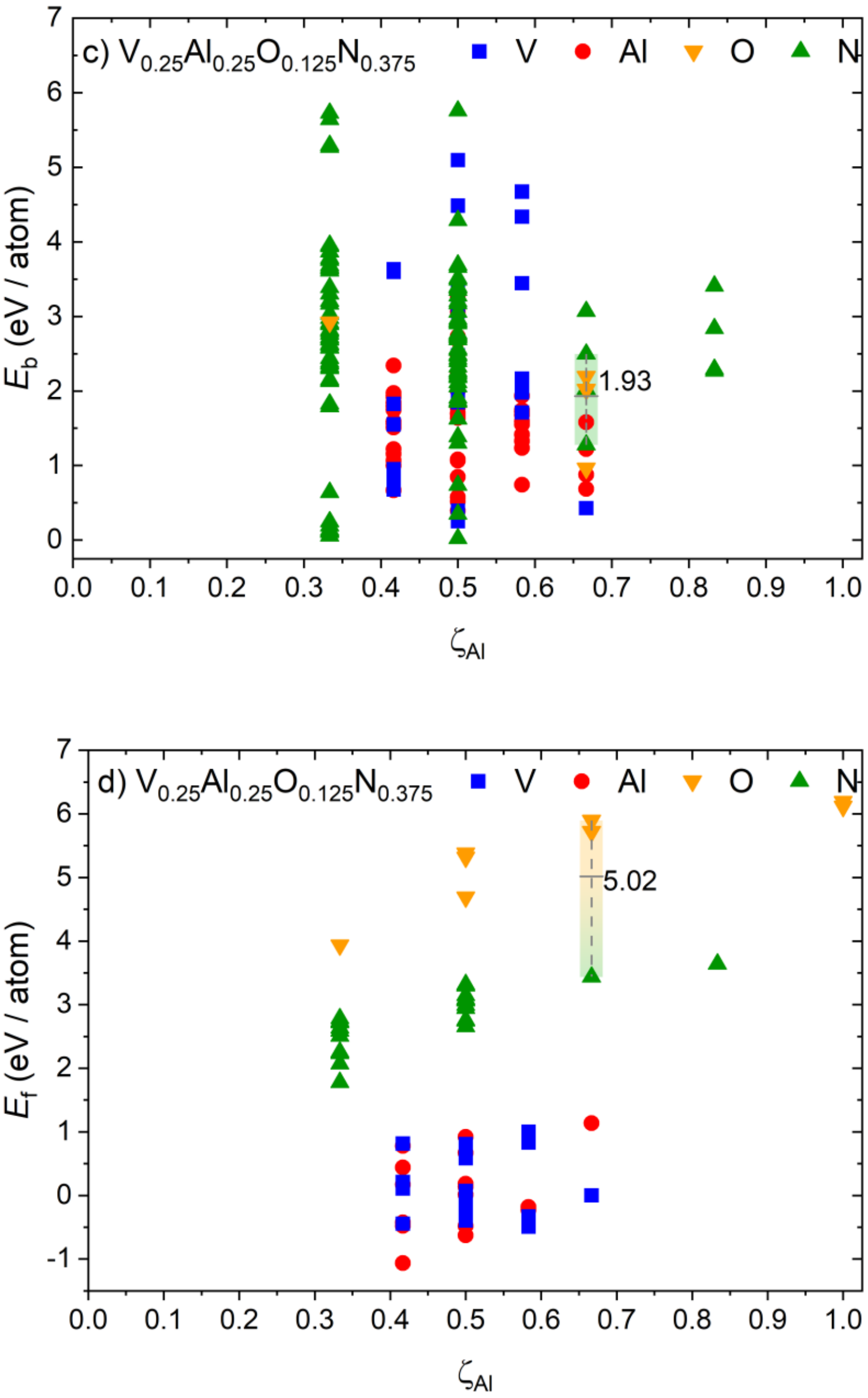

Figure 5: The individual energies required to overcome the migration barrier $E_b$ a) and c), and vacancy formation energies $E_f$ b) and d) as a function of Al fraction in the local environment ($\zeta_{Al}$) for V, Al, O, and N atoms in $V_{0.25}Al_{0.25}N_{0.50}$ and $V_{0.25}Al_{0.25}O_{0.125}N_{0.375}$ computed by DFT. The dashed lines identify the chemical environment $\zeta_{Al}$ exhibiting the average minimum activation energy calculated by averaging the three lowest individual $E_b$ and three lowest individual $E_f$ values (the average $E_b$ and $E_f$ values indicated in the figures). The colored rectangles indicate corresponding energy ranges.

The mechanical properties of as-deposited and annealed $V_{0.25}Al_{0.25}N_{0.50}$ and $V_{0.24}Al_{0.25}O_{0.11}N_{0.40}$ films are presented in Figure 6. The as-deposited $V_{0.25}Al_{0.25}N_{0.50}$ exhibits an elastic modulus of 422 ± 19 GPa, see Figure 6a), which is in good agreement with the DFT prediction of 437 GPa and the elastic modulus of approximately 425 GPa reported by Greczynski *et al.* [21]. Annealing to 700 °C increases the elastic modulus to 472 ± 29 GPa, coinciding with the onset of Al segregation revealed by APT, see Figure 3c). Upon further annealing to 950 °C, the elastic modulus decreases to 415 ± 23 GPa, consistent with the presence of the hexagonal B4 phase.

The as-deposited $V_{0.24}Al_{0.25}O_{0.11}N_{0.40}$ film exhibits an elastic modulus of 410 ± 23 GPa, exceeding the DFT-predicted value by approximately 14 %. While compressive stresses induced by ion bombardment are expected to contribute to this deviation, a quantitative stress determination is impeded by the strongly textured character of the thin films. Nevertheless, the measured values agree well with 395 ± 9 GPa reported by Schoof *et al.* [25] for HPPMS-synthesized $V_{0.22}Al_{0.27}O_{0.13}N_{0.38}$. Within the measurement uncertainty, the elastic modulus remains unchanged. This behavior is attributed to competing effects of nanoscale compositional fluctuations and stress relaxation during annealing. The observed reduction of average elastic modulus value after annealing at 1300 °C is concurrent with pronounced decomposition, see Figure 3j). Consequently, the elastic modulus of $V_{0.24}Al_{0.25}O_{0.11}N_{0.40}$ after annealing at 1200 °C remains comparable to that of $V_{0.25}Al_{0.25}N_{0.50}$ after annealing at 900 °C, highlighting the beneficial effect of O incorporation.

The hardness evolution is shown in Figure 6 b). The as-deposited $V_{0.25}Al_{0.25}N_{0.50}$ exhibits a hardness of 31.9 ± 1.6 GPa, in agreement with previously reported values of approximately 34 GPa [19] and 31.1 ± 0.9 GPa [25]. A moderate increase in hardness to 33.5 ± 2.7 is observed after annealing at 800 °C, suggesting age hardening, as APT data place the onset of segregation at 700 °C. At higher temperatures, hardness decreases due to the formation of the hexagonal B4 phase [24]. Comparing the maximum hardness attained after annealing at 800 °C with that measured after annealing at 950 °C reveals a reduction of approximately 16 %.

For as-deposited $V_{0.24}Al_{0.25}O_{0.11}N_{0.40}$, the hardness reaches 30.9 ± 1.5 GPa, comparable to the 32.0 ± 1.2 GPa reported by Schoof *et al.* [25] for $V_{0.22}Al_{0.27}O_{0.13}N_{0.38}$. In contrast to the $V_{0.25}Al_{0.25}N_{0.50}$, no significant hardness reduction is observed throughout the investigated annealing range. Even after annealing at 1300 °C, the hardness remains at 29.1 ± 2.1 GPa. Whereas the $V_{0.25}Al_{0.25}N_{0.50}$ undergoes a substantial hardness loss above 800 °C due to the formation of the hexagonal B4 phase, the hardness of the $V_{0.24}Al_{0.25}O_{0.11}N_{0.40}$ remains unchanged within experimental uncertainty up to 1300 °C. This demonstrates that O incorporation not only enhances the thermal stability but also preserves the mechanical performance at elevated temperatures.

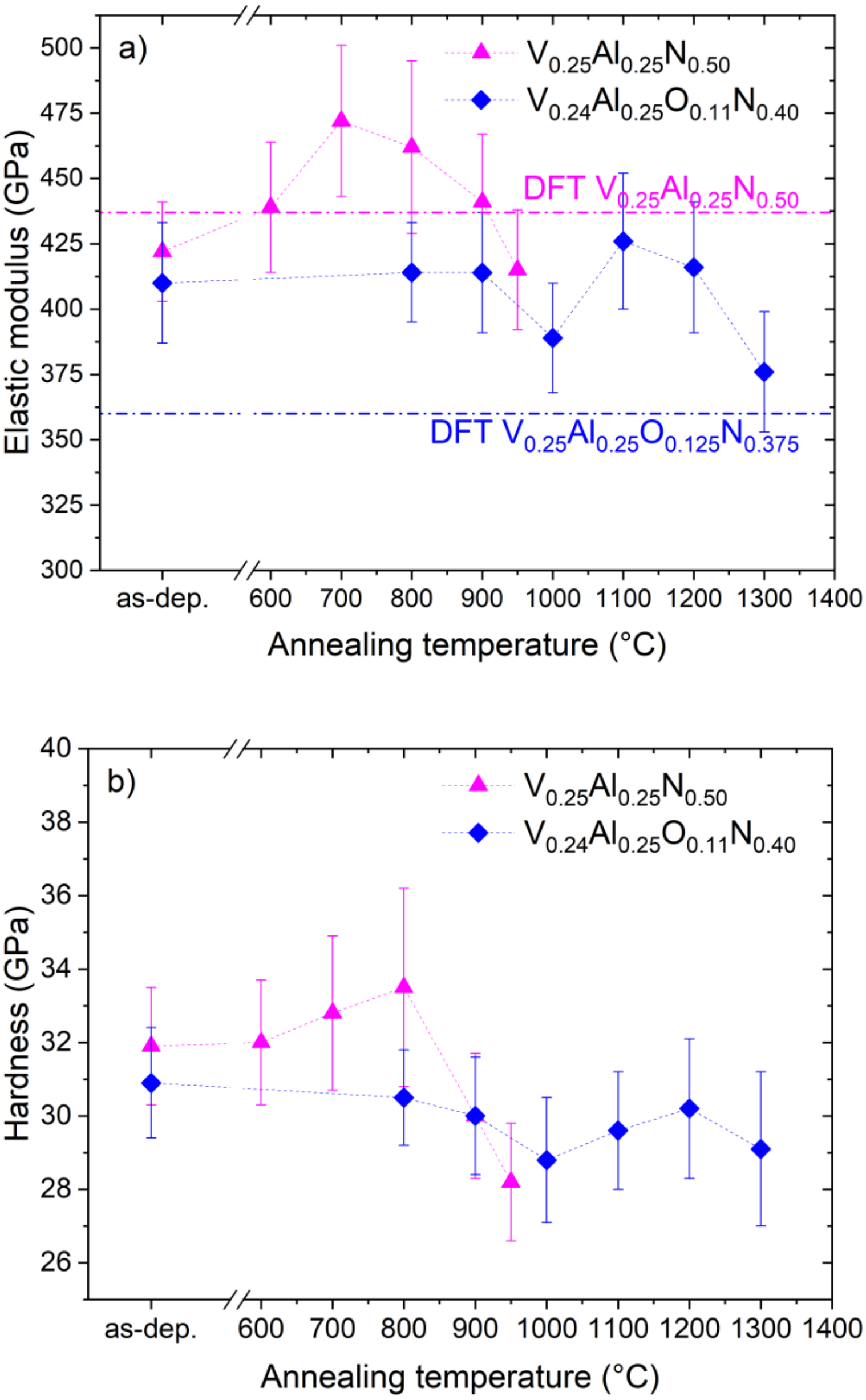

Figure 6: Measured and DFT calculated elastic modulus a) and hardness b) of as-deposited and annealed $V_{0.25}Al_{0.25}N_{0.50}$ and $V_{0.24}Al_{0.25}O_{0.11}N_{0.40}$.

## Conclusions

The thermal stability of metastable cubic B1 $V_{0.24}Al_{0.25}O_{0.11}N_{0.40}$ is examined in comparison to $V_{0.25}Al_{0.25}N_{0.50}$. Both film materials were synthesized utilizing high power pulsed magnetron sputtering at similar deposition conditions and vacuum annealed

for 30 minutes up to 950 and 1300 °C for $V_{0.25}Al_{0.25}N_{0.50}$ and $V_{0.24}Al_{0.25}O_{0.11}N_{0.40}$, respectively. The magnitude of the thermal stability of the metastable solid-solution nitride and oxynitride films is defined by the detection of the hexagonal B4 phase. SAED reveals a thermal stability limit for $V_{0.25}Al_{0.25}N_{0.50}$ films of 900 °C. In contrast, SAED of annealed $V_{0.24}Al_{0.25}O_{0.11}N_{0.40}$ films indicates the presence of the cubic B1 phase up to 1300 °C, with no evidence for the formation of hexagonal B4 decomposition products, indicating a thermal stability improvement exceeding 400 °C compared to the corresponding nitride. The atomistic origins of this extraordinary stability are examined by calculating $E_f$ for all constituent species together with $E_b$ governing mass transport on the metal and non-metal sublattices.

From the comparatively homogeneous oxygen concentration distributions identified in $V_{0.24}Al_{0.25}O_{0.11}N_{0.40}$ by APT and EDX local maps, it is evident that oxygen mobility is kinetically limited up to annealing temperatures of 1300 °C.

These observations are rationalized based on the predicted exceptionally high energy demand to form oxygen vacancies, prerequisite for both, mobility on the non-metal sublattice and subsequent decomposition of the metastable cubic B1 solid solution and hence the formation of the hexagonal B4 decomposition product. Hence, the exceptionally high $E_f$ for oxygen of 5.02 ± 1.37 eV/atom constitutes the rate-limiting step for atomic transport on the non-metal sublattice. Hence, the enormous energetic penalty for oxygen vacancy formation on the fully populated non-metal sublattice prevents mobility and hence kinetically limits the (energetically favorable) decomposition reaction. In addition to thermal stability enhancement, oxygen incorporation induced kinetic limitations also amplify the mechanical stability. While the hardness of $V_{0.25}Al_{0.25}N_{0.50}$ decreases substantially after annealing at 900 °C from 33.5 ± 2.7 to 30.0 ± 1.7 GPa as a result of the hexagonal B4 phase formation, the hardness and elastic modulus of the as-deposited $V_{0.24}Al_{0.25}O_{0.11}N_{0.40}$ remain, within the measurement error, unaffected by annealing up to 1300 °C and hence demonstrate retention of mechanical stability. Based on correlative, chemical-environment–dependent DFT data combined with spatially resolved compositional and structural investigations, it is demonstrated that the thermal and mechanical stability of metastable $V_{0.25}Al_{0.25}N_{0.50}$ and $V_{0.24}Al_{0.25}O_{0.11}N_{0.40}$ is governed by kinetic limitations. Furthermore, the results demonstrate that average $E_a$ comprising both $E_f$ and $E_b$, emerge as a quantitative predictor of the thermal stability of metastable film materials beyond vanadium–aluminum-based nitrides.

## Acknowledgements

The authors acknowledge financial support from the German Academic Exchange Service (DAAD) for mobility under the Program for Project-Related Personal Exchange (PPP) in 2024 with the Czech Republic, project no. 515702322 and the Ministry of Education, Youth and Sports of Czech Republic within MOBILITY project 8J24DE001. The authors gratefully acknowledge the computing time provided to them on the high-performance computer CLAIX at the NHR Center NHR4CES with project ID p0020883. MF gratefully acknowledges the Ministry of Education, Youth and Sports of Czech Republic within project LM2023039, and HEU COLOSSE project 101158464. GKN and JMS gratefully acknowledge the Ministry for Culture and Science of the State of North Rhine-Westphalia (MKW NRW) for supporting this work as part of the NHR funding. Accelerator operation at Uppsala University has been supported by the Swedish Research Council VR-RFI (#2023-00155). TEM analysis

was supported by grant no. VEKOP-2.3.3-15-2016-00002 and VEKOP-2.3.2-16-2016-00011 of the European Structural and Investment Funds.